\documentclass[12pt]{article}
\usepackage{geometry}
\usepackage[utf8]{inputenc}
\usepackage{enumitem,amssymb}
\usepackage{ragged2e}
\newlist{thematic}{itemize}{8}
\setlist[thematic]{label=$\square$}

\usepackage{graphicx}
\usepackage{wrapfig}
\usepackage{framed}
\usepackage{rotating}
\usepackage[hidelinks]{hyperref}
\usepackage{xcolor}
\usepackage{tablefootnote}
\usepackage[export]{adjustbox}

\usepackage[backend=biber, style=authoryear, natbib=true,
            maxcitenames=2, uniquelist=false, uniquename=false,
            maxbibnames=5, minbibnames=3]{biblatex}

\usepackage{xcolor}
\AtEveryCitekey{\color{blue}}
\usepackage{url}
\usepackage{subfig}
\usepackage{pifont}

\begin{document}
\thispagestyle{empty}
\raggedright
\Large

\textbf{The Roman GBTDS Commissioning Catalog} \linebreak
\normalsize

\textbf{Roman Core Community Survey}: Galactic Bulge Time Domain Survey
\linebreak

\noindent \textbf{Keywords:} \hfill Calibrations, Stellar Catalogs, Surface Densities \linebreak
\hspace*{\fill} Mosaics, Luminosity Functions \linebreak
\hspace*{\fill} Software, Point Spread Functions \linebreak
\hspace*{\fill} Roman Galactic Exoplanet Survey (RGES) \linebreak

\vspace{-0.2cm}
\textbf{Lead Authors:}

Sean K. Terry
 \linebreak						
University of Maryland, College Park
 \linebreak
skterry@umd.edu
 \linebreak

Jay Anderson
 \linebreak						
Space Telescope Science Institute
 \linebreak
jayander@stsci.edu
 \linebreak
 
\textbf{Co-authors:} Thomas Barclay (NASA GSFC), Rachael Beaton (STScI), Andrea Bellini (STScI), David P. Bennett (UMD), Aparna Bhattacharya (UMD), Luke Bouma (IPAC), Alison Crisp (OSU), Alison Duck (JPL), Ashley Elliott (NASA GSFC), B. Scott Gaudi (OSU), Ryusei Hamada (Osaka U), Kelsey Hoffman (SETI), Casey Lam (IPAC), Jessica R. Lu (UC Berkeley), Amber Malpas (OSU), Jorge Martinez-Palomera (UMBC), Julie McEnery (NASA GSFC), Peter McGill (LLNL), Greg Olmschenk (UMD), Dylan Paterson (OSU), Matthew Penny (LSU), Maxime Rizzo (NASA GSFC), Jason Rowe (Bishop's U), Joshua Schlieder (NASA GSFC), Stela Ishitani Silva (IPAC), Jennifer Sobeck (IPAC), Aikaterini Vandorou (IAP), Himanshu Verma (LSU), Robert Wilson (UMD)\\
\vspace{0.5cm}

\textbf{Abstract:} 
We present a preliminary, shared-risk catalog of point sources measured in Roman Space Telescope Commissioning images of the Galactic Bulge Time Domain Survey (GBTDS) fields taken as part of Commissioning Activity Request (CAR) 910, ``\textit{Early GBTDS Observations}" (PIs: T. Barclay, J. Sobeck). We reduced calibrated level-2 (L2) images into collated catalogs across all eight of Roman's WFI filters: $F062,\,F087$, $F106$, $F129,\,F146,\,F158,\,F184$, and $F213$. Our catalog contains over $190$ million photometric and astrometric measurements of ${\sim}57.5$ million individual sources. We describe our data reduction methods including characterization of the PSF model across the entire WFI focal plane array. Lastly, we measure luminosity functions and estimate stellar surface densities as a function of passband and location within the GBTDS footprint. One of our primary goals is to make this catalog available to the community as soon as possible to assist in preparing for the Roman Cycle 2 Proposals as well as Roman GBTDS Season 1.

\clearpage
\justifying
\pagenumbering{arabic}

\medskip
\section{Introduction}
The Nancy Grace Roman Space Telescope is NASA's newest large astrophysics mission which launched on August 30, 2026.  As one of four large surveys to be executed during the prime mission, the Roman Galactic Bulge Time Domain Survey (GBTDS) will monitor ${\sim}\,1.7$ sq.\ degrees toward the center of our Galaxy with a cadence of ${\sim}\,12$ minutes over the course of six 70.5 day seasons (\cite{rotac:2025a}, GBTDS DC in prep). Including exposure times and overheads (slews, settles, filter changes, etc.), the planned GBTDS total duration is 438 days with ${\sim}97\%$ of the time dedicated to high-cadence monitoring for microlensing events. The \textit{Roman} Galactic Exoplanet Survey (RGES) will leverage the GBTDS data to detect and characterize ${\sim}\,2000$ cold and free-floating exoplanets using gravitational microlensing \citep{penny:2019a, johnson:2020a}. This survey will carry out a statistical census of planetary systems in the Galaxy, from outer habitable zone to free-floating planets, including analogs to all of the planets in our Solar System with the mass of Mars or greater. The GBTDS will also enable a very broad range of additional science \citep{gaudi:2019a, terry:2023}, including the detection of isolated compact objects like neutron stars and black holes \citep{sajadian:2023a}, and $\sim 10^5$ hot and warm transiting planets with sizes down to a few Earth radii \citep{montet:2017a, wilson:2023a}. The transit and microlensing demographic constraints with Roman will provide the first statistical census of exoplanets within a single stellar population, complete to planets with radii and masses greater than twice that of the Earth over all semimajor axes, from zero to infinity.\\
\indent Since early September 2026, Roman has been undergoing commissioning, where critical components of the observatory have been deployed, checked out, and verified. This includes deployment of the high-gain antenna, deployable aperture cover, powering up of critical instruments like the Wide Field Instrument (WFI) and Coronagraph Instrument (CGI), and verification of flight-critical software. A long series of activities have been conducted on the observatory over the course of this 3$+$ month commissioning sequence. One commissioning activity that is particularly critical to the GBTDS is that of CAR 910, ``\textit{Early GBTDS Observations}" (PIs: T. Barclay, J. Sobeck). This CAR is also referred to as Program ID 1054. One of the main purposes of this CAR was to demonstrate fine-guiding in a crowded stellar field such as the Galactic bulge. This objective was successful, and as a result there now exist WFI images of the wide-area GBTDS footprint prior to the start of Season 1. This has motivated us to attempt to generate large catalogs with millions of GBTDS stars for use by the broader community to prepare GBTDS-related Roman Cycle 2 proposals and also to prepare for Roman Season 1 observations. This opportunity also allows us to test our crowded-field photometry routines on real Roman data and to generate very early point source catalogs (i.e. ``input catalogs") of many millions of sources in the GBTDS footprint that may undergo microlensing, transiting, or other types of transient events during the prime GBTDS mission.\\
\indent This Technical Note is organized as follows. In Section \ref{sec:data-performance} we describe the CAR 910 data and the performance of the observatory during each of the five major visits of this commissioning activity, as well as our data reduction techniques, PSF characterization, and stellar surface densities across WFI passbands and GBTDS field locations. We give details about the construction of our single-filter and merged catalogs in Section \ref{sec:catalog}. Section \ref{sec:photcal} includes details of our absolute photometric calibration as well as the depth and luminosity functions in our catalogs. We conclude the paper in Section \ref{sec:conclusion} with a brief discussion on the current limitations of the catalogs and implications for a future, deeper catalog.

\section{Commissioning Data and Observatory Performance} \label{sec:data-performance}
\begin{figure}[!h]
  \centering
  \includegraphics[width=0.9\textwidth]{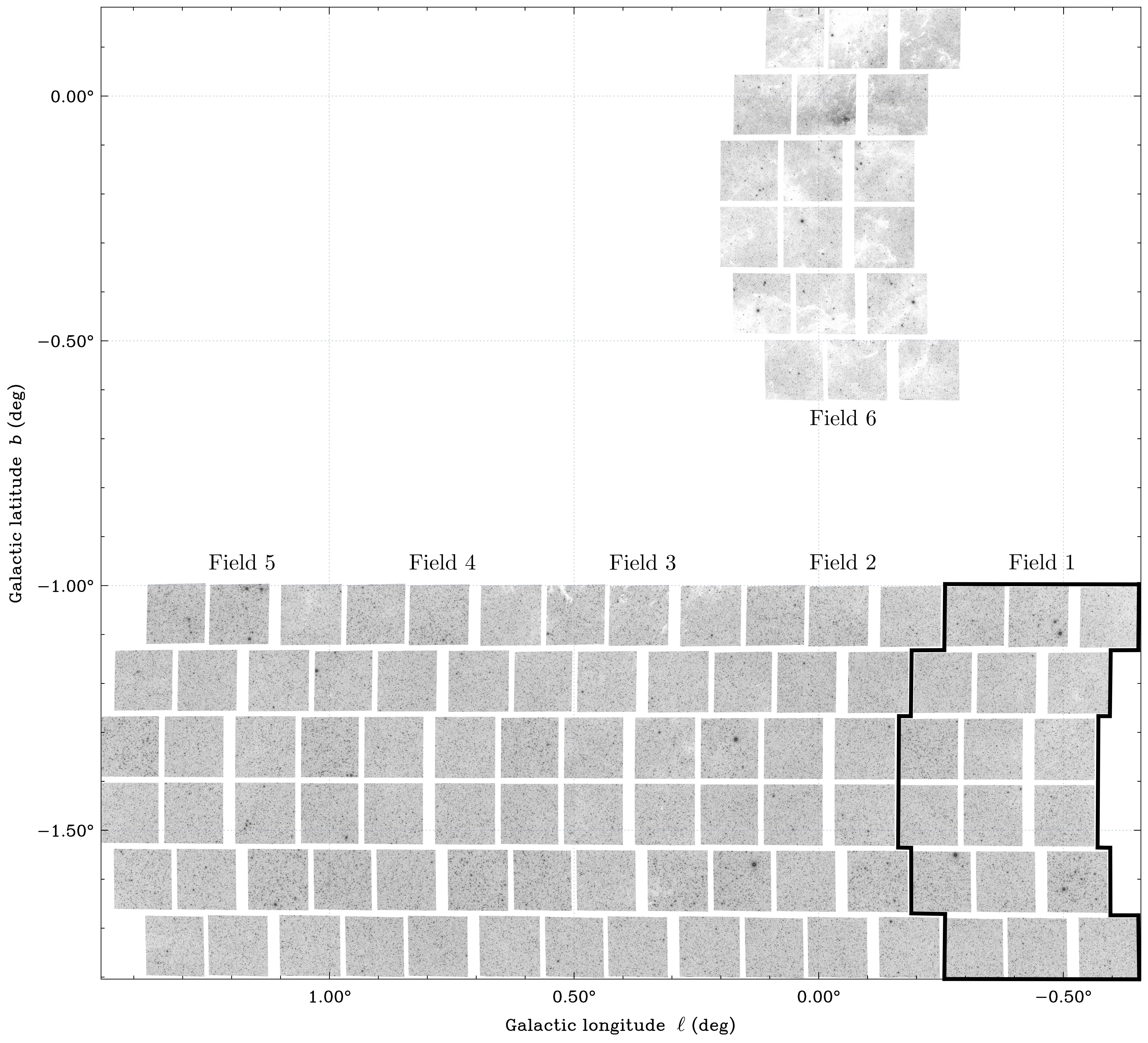}
  \caption{\footnotesize Full GBTDS imaging mosaic, in grayscale, generated from calibrated Level-2 (L2) data in the $F146$ passband. The GBTDS slew cycles are as follows: Field 1$\rightarrow$Field 2$\rightarrow$Field 3$\rightarrow$Field 4$\rightarrow$Field 5$\rightarrow$Field 6$\rightarrow$Field 1$\rightarrow$... The black outline denotes the full-frame 18 detector WFI in a single pointing.}
  \label{fig:GBTDS_mosaic}
\end{figure}

We present here data from early commissioning observations that were taken of the GBTDS fields in the Autumn orientation (PA=$270.6^\circ$). CAR 910 was designed to image the six GBTDS fields early in commissioning, with the observatory at the same position angle the main GBTDS survey will use during its Autumn seasons. Fields 1--5 form a contiguous strip at $-1.8^\circ \lesssim b \lesssim -1.0^\circ$ and $-0.6^\circ \lesssim \ell \lesssim 1.4^\circ$, and Field 6, which we also call the Galactic Center (GC) field, lies near $(\ell,\,b)\sim(-0.1^\circ,\,-0.2^\circ)$ (Figure \ref{fig:GBTDS_mosaic}). Each pointing images the sky with all 18 H4RG-10 detectors of the Wide Field Instrument (WFI). Each detector has $4088\times4088$ active pixels at a plate scale of ${\sim}0.11''$\,pix$^{-1}$, which gives ${\sim}0.28$\,deg$^2$ of active area per pointing. CAR 910 was executed in several parts, which we refer to as CAR 910.1 through 910.5 and we describe them in turn below. Throughout this paper we label the detectors WFI01--WFI18, although they are also sometimes referred to as SCA01--SCA18.

\subsection{CAR 910.1}
The first attempt to observe the Roman GBTDS fields was by CAR 910.1 on September 15, 2026. The observations were executed in the three primary GBTDS filters ($F087,\,F146$, and $F213$). This was very early in the commissioning phase, and many critical components of the observatory had not yet been verified or cleared when this execution plan occurred. Therefore nearly all of this imaging data is of degraded quality (e.g. telescope settling during first exposure, large jitter, broadened PSF profiles, etc.). Additionally, the boresight alignment matrix (BAM) was offset by as much as ${\sim}0.1$ degree due to the ground-based Science Instrument Aperture File (SIAF) being used in-flight. This led the field centers of CAR 910.1 to be misaligned with respect to the planned GBTDS field centers. For these reasons, we do not include any CAR 910.1 data in the commissioning catalog presented in this work.

\subsection{CAR 910.2}
The second execution plan (i.e. CAR 910.2) was conducted on September 29, 2026. By this time, several of the issues present during CAR 910.1 were resolved. The BAM was also updated with in-flight SIAF coordinates, allowing these pointings to exactly match the nominal GBTDS Autumn season pointings. Figure \ref{fig:GBTDS_mosaic} shows a single-exposure mosaic of CAR 910.2 in the $F146$ passband. We outline one of the fields (`Field 1') in black to denote the 0.28 sq. degree sky area covered by one WFI pointing. In total, CAR 910.2 covers a sky area of ${\sim}1.7$ sq. degrees.\\
\indent CAR 910.2 was conducted over the course of ${\sim}3.4$ hours and obtained a total of 35 epochs (exposures) in the primary $F146$ filter in each of the six fields. Additionally, five exposures in both secondary filters ($F087, F213$) were obtained at each of the six fields. All images in all filters were taken with 67s exposure time. We note that with far fewer exposures than a typical `weekly stack' of GBTDS data, the dither pattern used in CAR 910.2, called \texttt{SUB5}, samples much less of the pixel phase than we expect with nominal GBTDS data. However the stability of the telescope and overall image quality during this execution plan allows for reasonably reliable PSF photometry and astrometry. \\

\subsubsection{Data Reduction}
\label{sec:reduction}

We access the calibrated level-2 (L2) data from the Mikulski Archive for Space Telescopes (MAST)\footnote{\url{https://mast.stsci.edu/portal/Mashup/Clients/Mast/Portal.html}}. We retrieve the 18 WFI full-frame detectors across the six GBTDS fields, for a total of 108 WFI detectors per filter. Note all of the data we retrieve and analyze in this work were processed using \texttt{romancal v1.2.0} by the Science Operations Center (SOC). Reducing these data and collating the star lists into photometrically calibrated catalogs uses the following programs:
\begin{enumerate}
    \item roman1pass [Section \ref{sec:reduction}]
    \item \texttt{xym2mat} [Section \ref{sec:reduction}]
    \item \texttt{phot\_cal\_xym} [Section \ref{sec:photcal}]
\end{enumerate}

\begin{figure}[htbp]
  \includegraphics[width=1.0\textwidth]{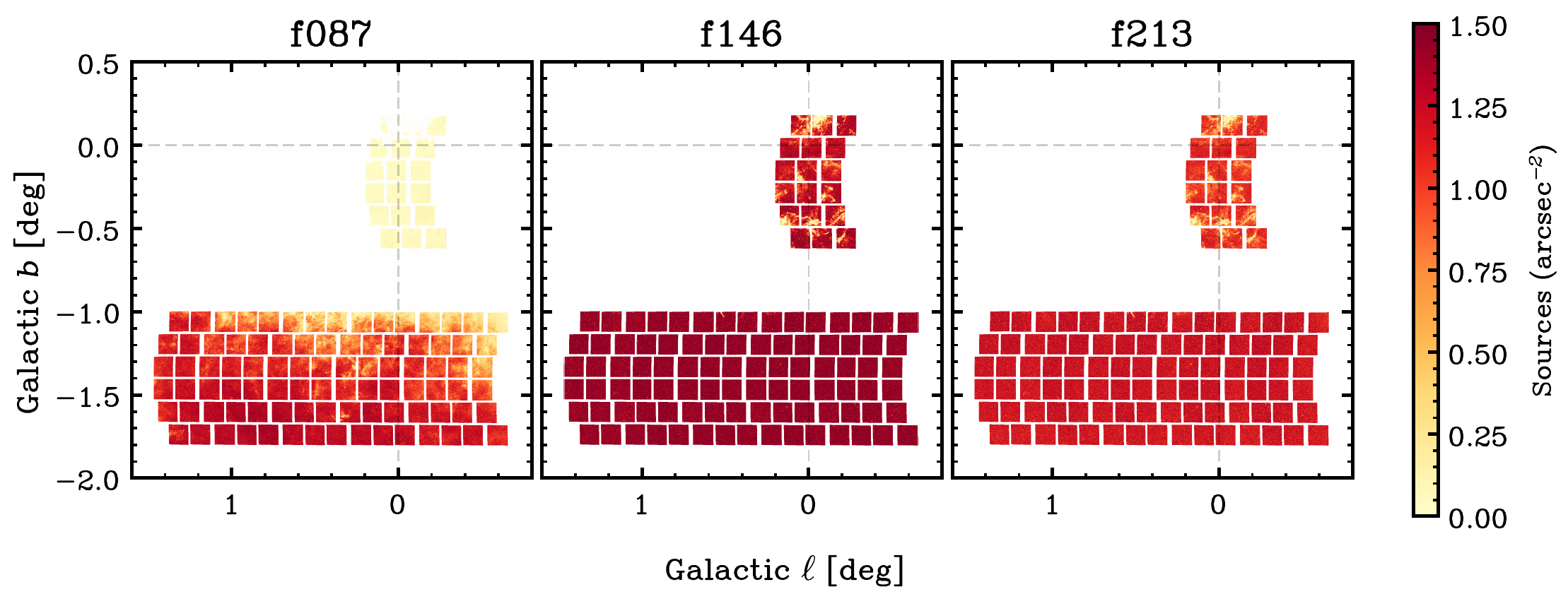}
  \caption{\footnotesize Surface densities in the primary GBTDS passbands ($F087$, $F146$, and $F213$) taken during CAR 910.2. The alignment and orientation from CAR 910.2 is identical to the nominal GBTDS Autumn season orientation. The source counts come from \texttt{rst1pass} detections in single 67s exposures.} 
  \label{fig:GBTDS_densities_primaryFilters}
\end{figure}

\noindent Roman1pass (also known as \texttt{rst1pass}\footnote{\url{https://www.stsci.edu/~jayander/RST1PASS/}}) was developed by J. Anderson and inherits legacy code from previous one-pass photometry programs \texttt{jwst1pass} and \texttt{hst1pass} \citep{anderson:2022a}. These codes are optimized for PSF fitting photometry on undersampled and crowded-field images. The code reads the L2 \texttt{$^*$\_cal.asdf} files directly and finds and measures sources in a single pass through each image, with no iterative neighbor subtraction. A pixel is labeled as a candidate star if it is the brightest pixel within a radius of \texttt{HMIN} pixels and if the flux above the local sky in its $3\times3$ pixel neighborhood exceeds \texttt{FMIN}. We use \texttt{HMIN}$\,=4$ and \texttt{FMIN}$\,=10$\,DN\,s$^{-1}$ for all three filters. \texttt{rst1pass} then fits each candidate with a spatially variable PSF model (see Section \ref{sec:psf}), using the central $3\times3$ pixels. Each fit gives a position, an instrumental magnitude $m=-2.5\log_{10}(f)$, where $f$ is the PSF-fit flux in DN\,s$^{-1}$, and a quality-of-fit parameter $q$, the absolute fit residual divided by the star's flux ($q=0$ is a perfect fit). Because the L2 images are already in count rates, $m$ is normalized to the exposure time. Stars whose brightest pixel reaches the saturation level are measured from their unsaturated pixels and flagged; we note their photometry and astrometry are less reliable (up to 50\% larger uncertainty) than for unsaturated stars. \texttt{rst1pass} also applies a detector-specific geometric distortion correction (GDC), derived by A. Bellini, to each position and adds a pixel-area correction to each magnitude, while keeping the raw pixel positions $(x,\,y)$ in its output.\\
\indent \texttt{xym2mat} solves for the transformation between star lists \citep{anderson:2022a, hosek:2020a}. In our case of single-exposure star lists, we use it to cross-identify each \texttt{rst1pass} star list with a Gaia DR3 \citep{vallenari:2023a} reference list and to verify the registration of each detector. The output of \texttt{xym2mat} is a transformed list of stars in the Gaia astrometric reference frame. Note we do not include columns with Gaia DR3 or DR4 parameters in \texttt{v0.1} of our commissioning catalog. Supplemental versions of the commissioning catalog may include some simple Gaia DR3 or DR4 parameters. Lastly, we compare our estimated positions with the Roman Science Operations Center (SOC) Level-4 (L4) catalog available at MAST. We find our astrometry largely agrees with the L4 catalog positions within 2--18\,mas, with a scatter of ${\sim}10$\,mas. Additional comparisons between our astrometry/photometry and the L4 catalog are given in Sections \ref{sec:catalog} and \ref{sec:photcal}.\\
\indent Figure \ref{fig:GBTDS_densities_primaryFilters} shows the surface density of \texttt{rst1pass} detections across the GBTDS fields in the three primary filters ($F087$, $F146$, and $F213$), and Table \ref{tab:prinmary-detections} lists the number of detections per field in these filters. In Fields 1--5, a single $F146$ exposure yields ${\sim}2.8\times10^5$ sources per detector, or ${\sim}1.4$ sources arcsec$^{-2}$. Because dust is less impactful, the near-infrared counts are almost constant across the lower-five fields. The Field 1--5 counts agree to within 4\% in $F146$ and within 2\% in $F213$. This suggests that crowding, not photon noise, sets the detection limit at these longer wavelengths. In contrast, the optical source counts ($F087$) rise by a factor of 1.3 from Field 1 to Field 5. They also show patchy structure in the top few rows of detectors ($-1.3^\circ<b<-1.0^\circ$) which is clearly due to dust along these optical sightlines. Unsurprisingly, the optical source counts are drastically reduced in field 6 (GC) due to extremely high extinction that reaches $A_V\,{\sim}\,30$ \citep{schodel:2010a, fritz:2011a}. A single $F087$ exposure there yields only $1.6\times10^5$ sources across all 18 detectors, 24$\times$ fewer than $F146$. Finally, $F146$ records an order of magnitude more saturated stars than $F087$ and $F213$ because of its very wide passband. Stars appear to saturate around $F146$ AB\,$\sim15.7$ compared with AB mags between\,$13.1$--$14.5$ for the other filters (Table \ref{tab:depth}).

\begin{table}[!h]
\centering
\caption{Raw detections using \texttt{rst1pass} on the primary filters} 
\label{tab:prinmary-detections}
\begin{tabular}{lcccc}
Filter &  Field & Unsatd. Sources & Sat. Sources & log\,($N$/WFI) \\
        \hline\hline
        $F087$ & 1 & 2,930,677 & 5,619 & 5.213\\
        {} & 2 & 3,517,786 & 7,190 & 5.292\\
        {} & 3 & 3,351,650 & 7,288 & 5.271\\
        {} & 4 & 3,858,161 & 9,128 & 5.332\\
        {} & 5 & 3,933,641 & 10,326 & 5.341\\
        {} & 6 & 159,311 & 1,505 & 3.951\\
        \hline
        Total: & {} & \textbf{17,751,226} & \textbf{41,056} & \textbf{5.217}\\
        \hline
        \hline
        $F146$ & 1 & 5,046,394 & 85,695 & 5.455\\
        {} & 2 & 5,058,458 & 96,879 & 5.457\\
        {} & 3 & 5,027,851 & 96,388 & 5.454\\
        {} & 4 & 5,023,483 & 105,939 & 5.455\\
        {} & 5 & 4,922,883 & 99,293 & 5.446\\
        {} & 6 & 3,870,769 & 30,634 & 5.336\\
        \hline
        Total: & {} & \textbf{28,949,838} & \textbf{514,828} & \textbf{5.436}\\
        \hline
        \hline
        $F213$ & 1 & 4,124,023 & 18,226 & 5.362\\
        {} & 2 & 4,133,781 & 17,530 & 5.363\\
        {} & 3 & 4,117,841 & 17,366 & 5.361\\
        {} & 4 & 4,154,569 & 18,553 & 5.365\\
        {} & 5 & 4,096,115 & 17,779 & 5.359\\
        {} & 6 & 3,274,525 & 20,739 & 5.263\\
        \hline
        Total: & {} & \textbf{23,900,854} & \textbf{110,193} & \textbf{5.347}\\
        \hline
\end{tabular}
\\
\vspace{0.2cm}
{\footnotesize{\textbf{Note}. log($N$/WFI) gives the number density of sources per WFI detector in each field.}\par}
\end{table}

\subsubsection{PSF Variability Across Focal Plane Array (FPA)}
\label{sec:psf}

\begin{figure*}[!h]
  \includegraphics[width=1.0\textwidth]{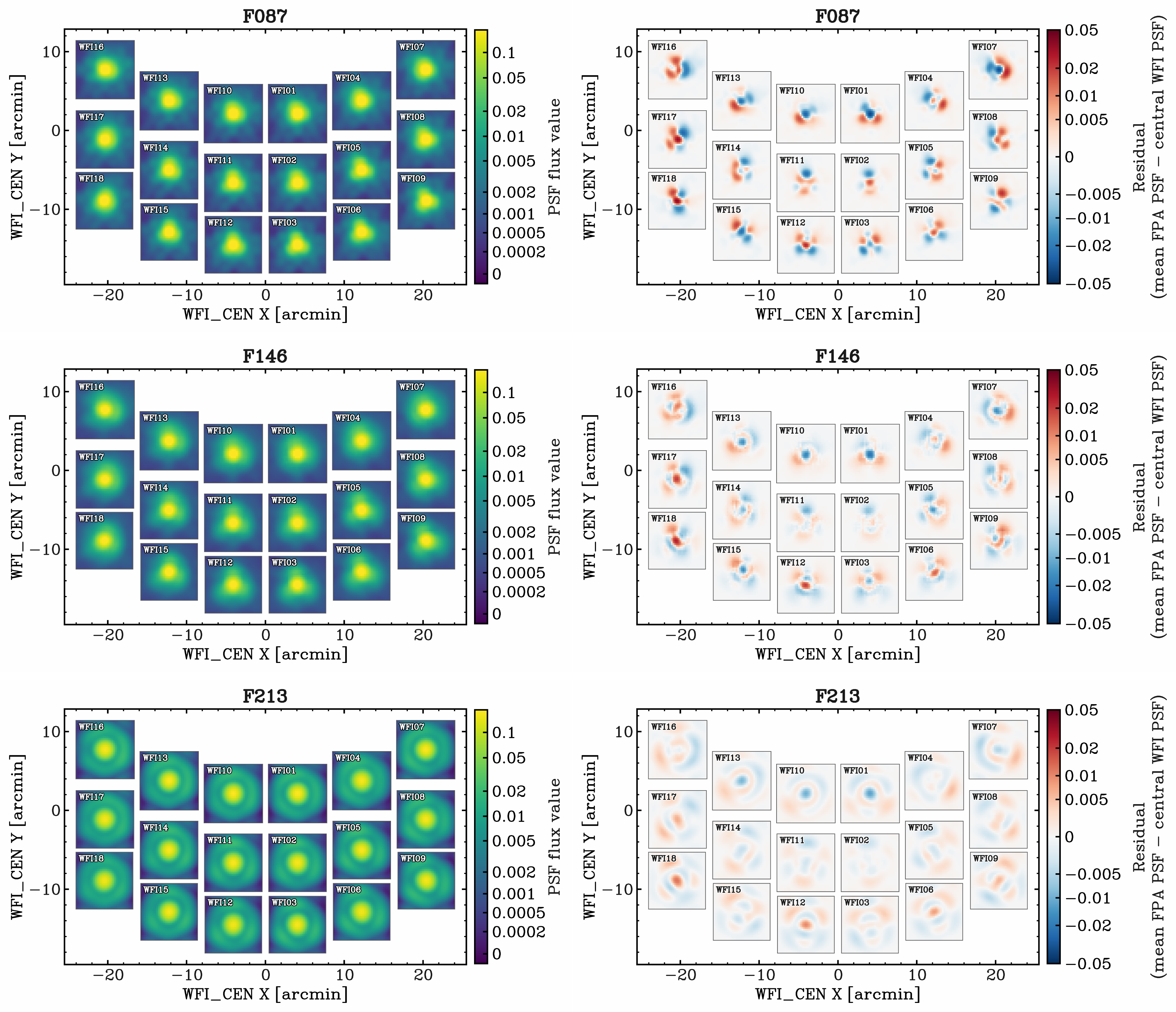}
  \caption{\footnotesize A comparison of the PSFs across the WFI focal plane in the primary GBTDS filters ($F087$, $F146$, $F213$). \textit{Left Column:} the central fiducial PSF of each detector in the \texttt{WFI\_CEN} frame. Each panel shows the central $\pm4$ detector pixels and is enlarged to fill the detector outline. The outline gives the PSF position, not the scale. The colorbar is given in units of the fraction of the star's flux per pixel. \textit{Right Column:} residuals showing the mean of the 18 central PSFs minus each detector's central PSF. The colorbar gives the peak to peak variation in log space.}
  \label{fig:primaryFilters_fpa}
\end{figure*}

\begin{figure}[!h]
  \hspace*{0.1\textwidth}
  \includegraphics[width=0.8\textwidth]{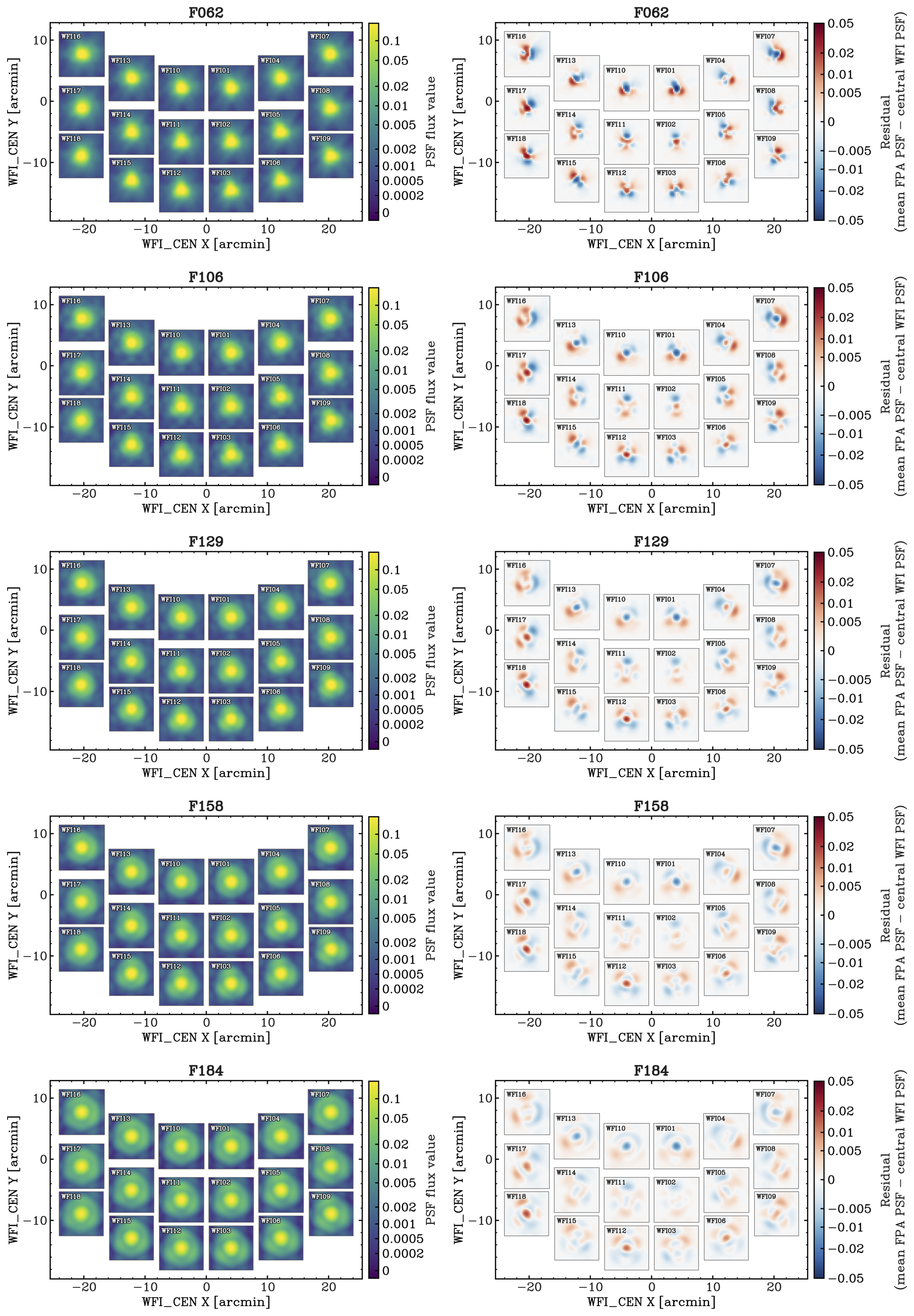}
  \caption{\footnotesize Same as Figure \ref{fig:primaryFilters_fpa}, but for the snapshot filters ($F062$, $F106$, $F129$, $F158$, $F184$).}
  \label{fig:snapshotFilters_fpa}
\end{figure}

The \texttt{rst1pass} code fits every star with a library PSF in the ``standard PSF'' (STDPSF) format originally developed for HST \citep{anderson:2006a, anderson:2022a}. For each filter and detector, the library holds a $5\times5$ grid of fiducial PSFs spaced evenly across the detector. Each fiducial PSF is a $101\times101$ array sampled at four times the detector pixel scale, which covers a radius of 12.5 detector pixels. \texttt{rst1pass} then interpolates between the fiducial PSFs to the position of each star in each detector. For $F062$, $F087$, $F106$, $F129$, $F158$, $F184$, and $F213$, we use the \texttt{STDPSF\_RST} libraries\footnote{\url{https://www.stsci.edu/~jayander/RST1PASS/LIB/STDPSFs/}}, which are normalized to unit flux within a radius of 5.5 pixels. For $F146$, we use an earlier library (A. Bellini) that is normalized to unit flux within 12 pixels. We will see this difference in $r_{\rm norm}$ between filters in Table \ref{tab:photcal}, and the reason for the difference is explained further in Section \ref{subsec:f146-color}. All PSF libraries are generated from empirical measurements of isolated stars in CAR 138 (LMC Touchstone Field, PI: A. Bellini).\\
\indent Figures \ref{fig:primaryFilters_fpa} and \ref{fig:snapshotFilters_fpa} show how the PSF changes across the WFI FPA in the CAR 910.2--910.5 data. The left column of each figure shows the central fiducial PSF of each detector (at pixel position $[X,Y] = (2044,\,2044)$), displayed at the detector's position in the \texttt{WFI\_CEN} frame. Each WFI panel shows the central $\pm4$ detector pixels ($\pm0.44''$). The right columns of Figure \ref{fig:primaryFilters_fpa} and \ref{fig:snapshotFilters_fpa} show the mean of each WFI's central PSF (i.e. the mean FPA PSF) minus each detector's own central PSF. We observe variations in these PSF residuals of $\pm4\%$.\\
\indent The WFI PSF is undersampled in every filter, most strongly in the bluest filters. For a star centered on a pixel, the central pixel holds on average 38\% of the PSF flux in $F087$, 26\% in $F146$, and 17\% in $F213$. This central-pixel fraction varies from detector to detector by roughly 10\% peak to peak. In the residual maps (lower panels of Figure \ref{fig:primaryFilters_fpa}), the largest difference from the FPA mean reaches 0.012 ($F213$) of the star's total flux in a single pixel, or 7--13\% of the PSF peak. The residuals are largest in the blue filter and decrease steadily toward $F213$. The largest residuals occur in WFI01 (in $F087$) and WFI18 (in $F213$), followed by WFI07, WFI10, WFI12, and WFI17. The detectors with PSFs closest to the focal-plane mean are WFI02, WFI08, and WFI14. In bluer filters the residuals are mostly dipoles and asymmetric, coma-like patterns that shift the light centroid. In redder filters, they are mainly ring-like due to changes in the size of the diffraction core and the first Airy ring from detector to detector.\\
\indent The PSF also varies within each detector, although at a much lower level than across the FPA. The largest difference between a detector's central PSF and the average of its 25 fiducial PSFs is typically 2--4$\times$ smaller than the difference between detectors. In these crowded bulge fields, the main consequence is that a single PSF per filter would introduce position-dependent photometric and astrometric errors at the several percent level. This is why we use empirically derived library PSFs that are both detector-specific and spatially variable within each detector.

\subsection{CAR 910.3, 910.4, and 910.5}

CARs 910.3, 910.4, and 910.5 were the third, fourth, and fifth execution plans of this commissioning activity. These visits occurred at various times between October 7 and October 19, 2026. Altogether, they provide five snapshot filter observations ($F062$, $F106$, $F129$, $F158$, $F184$) of a large sky area in the Galactic bulge region which includes the GBTDS fields. The goal of these subsequent CARs was to provide a very large multi-color mosaic image of the central Milky Way region to be used as first look observations (FLO) in public release material. \\
\indent All images in the CAR 910.3 and 910.4 snapshot filters were obtained with 60s exposures and were executed using the \texttt{LINEGAP3\_1} dithering sequence. CAR 910.5 used the same 60s exposure times, but it used a different dithering strategy called \texttt{7 by 4 grid (mosaic 3)}. The purpose of this was inter-mosaic gap filling, which we explain in more detail in Section \ref{sec:wide-field-mosaic}.

\subsubsection{Multi-color Wide Field Mosaic} \label{sec:wide-field-mosaic}
The wide-field mosaic covers approximately 10 sq. deg of sky, between Galactic coordinates of $1.6^\circ > \ell > -1.2^\circ$ and $-2.2^\circ < b < 1.2^\circ$. The mosaic is composed of approximately 12 billion Roman pixels.
For each snapshot filter, the mosaic consists of 28 visits of three exposures each, for a total of 1,512 detector images per snapshot filter. As mentioned previously, the dither strategy during most of these visits followed the \texttt{LINEGAP3\_1} pattern, which ensures the inter-detector gaps of the individual pointings are covered. After CAR 910.3 and 910.4 were executed, we noticed small (few sq. arcminute) gaps between some of the large-scale mosaic tiles. As a result of this, CAR 910.5 was executed to both fill these inter-mosaic gaps and to get final multi-color coverage in some remaining pointings. In total, the mosaic covers the GBTDS fields and the surrounding bulge contiguously over ${\sim}3^\circ\times3^\circ$.

\begin{figure}[!h]
  \includegraphics[width=1.0\textwidth]{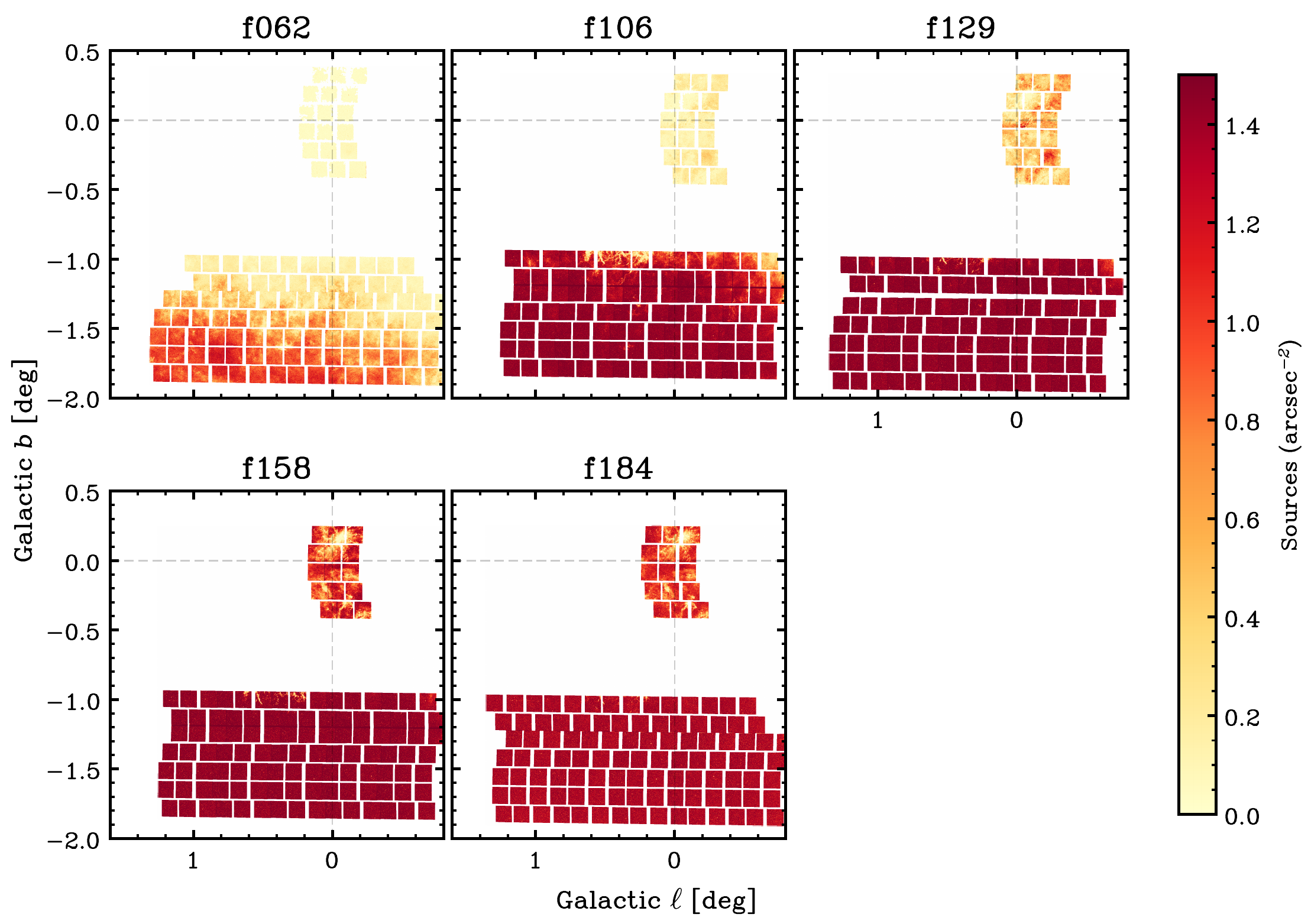}
  \caption{\footnotesize Same as Figure \ref{fig:GBTDS_densities_primaryFilters} but in the snapshot GBTDS passbands ($F062$, $F106$, $F129$, $F158$, and $F184$). These snapshot filter observations come from CARs 910.3, 910.4, and 910.5, which had various alignment offsets from the nominal GBTDS pointings. We describe these offsets in more detail in Section \ref{subsec:car910.5}.} 
  \label{fig:GBTDS_densities_snapshotFilters}
\end{figure}

\begin{figure}[!h]
  \centering
  \includegraphics[width=0.7\textwidth]{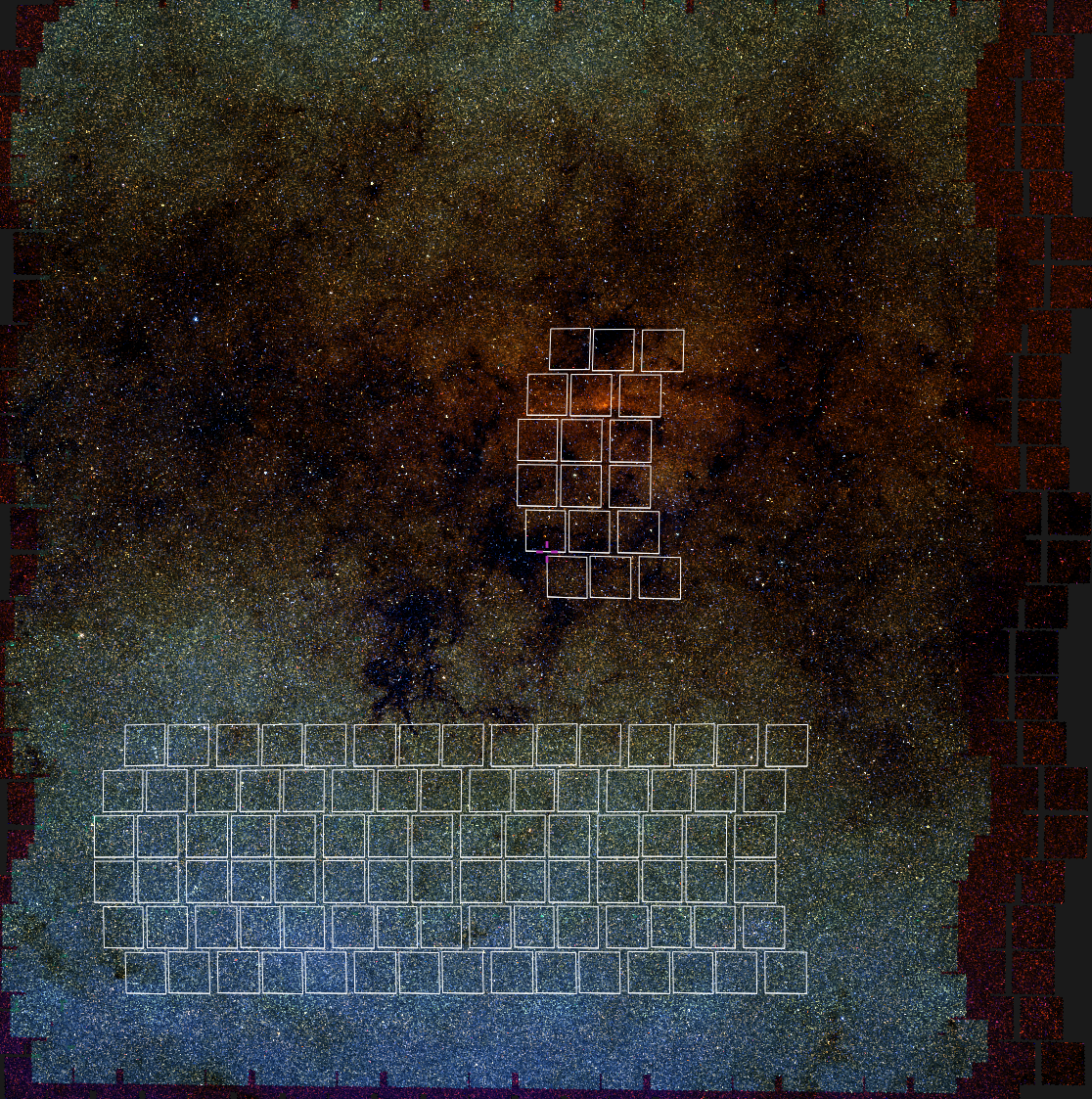}
  \caption{\footnotesize Full Galactic Bulge Color Mosaic covering ${\sim}10$\,deg$^2$. The white outlines show the detector footprints of the six GBTDS Autumn fields (PA$\,=270.6^\circ$). Galactic north is up.}
  \label{fig:bulge_mosaic}
\end{figure}

A low-resolution version of the full mosaic can be seen in Figure \ref{fig:bulge_mosaic}, where we see the large-scale dust structure around the GBTDS fields. Fields 1--5 (lower white outlined fields in Figure \ref{fig:bulge_mosaic}) sit in a region of relatively low and smooth extinction. Avoiding high extinction areas for the primary microlensing fields (lower five) was one of the driving motivations that led the ROTAC to recommend these final lower field placements \citep{rotac:2025a}. The region around the GC field (upper white outlined field in Figure \ref{fig:bulge_mosaic}) is heavily reddened, and a series of dust and gas lanes can be seen surrounding the GC and in between the GC field and the top of Fields 1--5. Some of these sightlines coincide with the low-density patches we observe in the surface-density map (Figure \ref{fig:GBTDS_densities_primaryFilters}), particularly in the optical $F087$.

\begin{table}[!h]
\centering
\caption{Raw detections using \texttt{rst1pass} on the snapshot filters}
\label{tab:snapshot-detections}
\begin{tabular}{lcccc}
\hline
        Filter &  Field & Unsatd. Stars & Sat. Stars & log\,($N$/WFI) \\
        \hline\hline
        $F062$ & 1 & 1,225,460 & 1,773 & 4.767\\
        {} & 2 & 1,607,396 & 1,368 & 5.030\\
        {} & 3 & 2,151,789 & 2,176 & 5.011\\
        {} & 4 & 2,387,174 & 2,382 & 5.056\\
        {} & 5 & 2,599,487 & 2,765 & 5.093\\
        {} & 6 & 135,231 & 731 & 3.878\\
        \hline
        Total: & {} & \textbf{10,106,537} & \textbf{11,195} & \textbf{4.937}\\
        \hline
        \hline
        $F106$ & 1 & 4,928,554 & 11,963 & 5.372\\
        {} & 2 & 5,586,618 & 15,230 & 5.426\\
        {} & 3 & 5,525,800 & 15,881 & 5.421\\
        {} & 4 & 5,636,283 & 17,062 & 5.430\\
        {} & 5 & 5,782,831 & 18,510 & 5.441\\
        {} & 6 & 525,867 & 1,479 & 4.467\\
        \hline
        Total: & {} & \textbf{27,985,953} & \textbf{80,125} & \textbf{5.358}\\
        \hline
        \hline
        $F129$ & 1 & 5,890,353 & 21,217 & 5.449\\
        {} & 2 & 6,043,909 & 25,045 & 5.461\\
        {} & 3 & 6,002,318 & 24,936 & 5.458\\
        {} & 4 & 6,008,243 & 25,739 & 5.458\\
        {} & 5 & 6,024,543 & 26,453 & 5.460\\
        {} & 6 & 1,487,255 & 2,262 & 4.918\\
        \hline
        Total: & {} & \textbf{31,456,621} & \textbf{125,652} & \textbf{5.410}\\
        \hline
        \hline
        $F158$ & 1 & 5,903,727 & 26,679 & 5.451\\
        {} & 2 & 5,980,667 & 31,015 & 5.457\\
        {} & 3 & 5,935,384 & 30,742 & 5.453\\
        {} & 4 & 5,925,271 & 31,251 & 5.453\\
        {} & 5 & 5,937,623 & 31,830 & 5.454\\
        {} & 6 & 2,677,283 & 7,428 & 5.253\\
        \hline
        Total: & {} & \textbf{32,359,955} & \textbf{158,945} & \textbf{5.433}\\
        \hline
        \hline
        $F184$ & 1 & 5,328,506 & 17,964 & 5.406\\
        {} & 2 & 5,397,773 & 19,903 & 5.412\\
        {} & 3 & 5,399,615 & 19,698 & 5.412\\
        {} & 4 & 5,405,911 & 20,189 & 5.412\\
        {} & 5 & 4,858,281 & 17,877 & 5.409\\
        {} & 6 & 2,766,689 & 9,205 & 5.267\\
        \hline
        Total: & {} & \textbf{29,156,775} & \textbf{104,836} & \textbf{5.394}\\
        \hline
\end{tabular}
\\
\vspace{0.2cm}
{\footnotesize{\textbf{Note}. The number density log($N$/WFI) accounts for the non-standard number of detectors in each snapshot filter field.}\par}
\end{table}

\subsection{GBTDS Subset in the Wide Field Mosaic}\label{subsec:car910.5}
Our goal in this Technical Note is to provide a preliminary catalog of point sources that lie within the GBTDS footprint on the sky. As a result, we acquire WFI snapshot filter images from CAR 910.3, 910.4, and 910.5 that overlap only with the nominal GBTDS pointings. As mentioned earlier, the tiling strategy for these execution plans followed a different method than was used for CAR 910.1 and CAR 910.2. This leads to uneven coverage of the GBTDS footprint, meaning multiple individual pointings of the WFI covered partial regions of the GBTDS footprint in successive visits. This required us to search MAST for the snapshot filter data in the form of a sky coordinate cone search centered at the boresight pointing of Field 3 (center of GBTDS Autumn; RA = 17:51:56.48, DEC = -29:21:27.72) and Field 6 (GC; RA = 17:46:15.53, DEC = -29:07:56.54). Since CAR 910.3, 910.4, and 910.5 were conducted at different times and with small arbitrary offsets for gap filling, there is no single consistent pointing between all five passband images that allows us to exactly match each of their WFI pointings to each other. This means there are some small regions where the snapshot filter images we selected are outside of the nominal GBTDS footprint as well as small regions that miss minor portions of the GBTDS footprint. The largest GBTDS areas affected by this are the lowest three WFI detectors (WFI07, WFI08, WFI09) in Field 6, in the GC field around $b = -0.5^\circ$. However, in total, our selection of snapshot filter data from these subsequent CARs covers more than 95\% of the GBTDS footprint.\\
\indent For our GBTDS-selected CAR 910.3, 910.4, 910.5 images, we follow the same data reduction procedure outlined in Section \ref{sec:reduction}. Importantly, we reduce only a single exposure in each pointing and filter. Figure \ref{fig:GBTDS_densities_snapshotFilters} shows surface density maps of \texttt{rst1pass} detections across the GBTDS fields in the five snapshot filters ($F062$, $F106$, $F129$, $F158$, and $F184$), and Table \ref{tab:snapshot-detections} lists the number of detections per field in these filters. For the same reasons we described in Section \ref{sec:reduction}, the star counts in the near-IR are least affected by dust as expected. The surface density in these redder snapshot filters closely resembles those of the $F146$ and $F213$ primary filter star counts. As expected, the bluest passband ($F062$) has the lowest surface density across all filters in both the lower-five fields and the GC field.

\section{Building the Catalog} \label{sec:catalog}
As described in Section \ref{sec:reduction}, we generate one catalog per filter from the output of \texttt{rst1pass}, followed by a multi-filter catalog matched on the sky. We construct the merged catalog with a custom script: \texttt{sky\_catalog.py} that matches by sky coordinate (RA, DEC). Matching in RA and DEC, rather than in transformed detector coordinates, avoids having to keep track of which detectors overlap between pointings, which differ from filter to filter. As can be seen in Figure \ref{fig:GBTDS_densities_snapshotFilters}, there are very small overlapping regions in some of the WFI pointings where the same star is captured in two different images.\\
\indent For the single-filter catalogs, we first remove poor fits: unsaturated detections with $q>0.5$ or $q<0$. Saturated stars are kept regardless of their $q$ values because their fits often have large $q$. This is an unavoidable effect from \texttt{rst1pass} fitting the unsaturated pixels surrounding the saturated central core pixels. We then compute each star's position from the \texttt{gwcs} of its image and merge repeated detections of the same star from overlapping exposures with a one-to-one nearest-neighbor match. In the case of a small number of merged (duplicate) stars, their positions, fluxes, and $q$'s are averaged over the two exposures that measured them. Table \ref{tab:catalog_rows} lists the number of stars in each single-filter catalog. Together the eight catalogs contain $1.98\times10^8$ individual measurements of $5.75\times10^7$ unique sources.\\
\indent We merge the eight single-filter catalogs into one master catalog with sequential one-to-one matches within $0.06''$. A star's reported position in the merged catalog comes from the first filter that measured it, by default this is the $F146$ measurement wherever $F146$ has coverage. Where $F146$ did not measure a source, the subsequent positions reported in the merged catalog are in the order: $F213$, $F087$, $F158$, $F129$, $F184$, $F106$, $F062$. We provide two useful columns in the master merged catalog [\texttt{pos\_row}, \texttt{F\_row}], which tie the sources in the merged catalog back to each of their individual per-filter measurements in the single-filter catalogs. Lastly, after our matching routine, we find the median separation between a star's position in a given filter and its mean position across all filters (that have a measurement) is 8--10\,mas, and 95\% of matches fall within 31--34\,mas.\\
\indent In the merged catalog, each source has a unique identifier, which is the first column called [\texttt{id}], in the format \texttt{RGESHHMMSS.SSS$\pm$DDMMSS.SS} (e.g., \texttt{RGES175301.813-294226.09}). For each filter, the catalog gives the AB magnitude, the instrumental magnitude, the mean $q$, a saturation flag, the separation from the mean position, and a coverage count $N_{\rm cov}$: the number of exposures in that filter whose footprint (the detector edge inset by 5 pixels) contains the source. An empty value for a magnitude that has $N_{\rm cov}>0$ means that there was a non-detection in the given filter that observed that sky position. An empty magnitude value that has $N_{\rm cov}=0$ means that the given filter never observed it, either because the position is outside that filter's pointings or because it falls in a detector gap.

\begin{table}[!h]
\centering
\caption{Number of quality ($0 < q < 0.5$) sources in each single-filter catalog and in the merged multi-filter catalog.}
\label{tab:catalog_rows}
\begin{tabular}{lr}
\hline
Catalog & Sources \\
\hline
$F062$ & 9,754,640 \\
$F087$ & 17,633,877 \\
$F106$ & 27,207,710 \\
$F129$ & 30,960,458 \\
$F146$ & 28,889,444 \\
$F158$ & 31,309,135 \\
$F184$ & 28,541,713 \\
$F213$ & 23,494,202 \\
\hline
Merged (all filters) & 57,476,924 \\
\hline
\end{tabular}
\end{table}

\section{Photometric Calibration and Zeropoints}
\label{sec:photcal}
We have developed a lightweight Python code to perform the absolute photometric calibration of our per-filter star lists, which we call \texttt{phot\_cal\_xym}. Our calibration of the \texttt{rst1pass} measured fluxes follows the form:
\begin{equation} \label{phot_calib}
    \textrm{AB mag} = m_{\textrm{inst}} + \textrm{ZP}_{\textrm{AB}} - 2.5\textrm{log}(\textrm{EE})
\end{equation}

\noindent where $m_{\rm inst}$ is the \texttt{rst1pass} instrumental magnitude. There is a pixel-area correction term that we apply to the instrumental magnitude. This comes from the GDC which uses a reference pixel 0.4\% larger than the nominal \texttt{romancal} pixel area. We measured this effect on WFI01 by comparing the GDC pixel-area map with the one derived from the image's \texttt{gwcs} metadata. The two maps agree in shape to $5\times10^{-4}$\,mag. ZP$_{\rm AB}=-2.5\log_{10}\!\left(C\times10^{6}\,\Omega_{\rm pix}/3631\right)$ is the AB zeropoint of the image. Here $C$ is the photometric conversion factor in MJy\,sr$^{-1}$ per DN\,s$^{-1}$, $\Omega_{\rm pix}$ is the nominal pixel area in steradians, and 3631\,Jy is the AB reference flux density. Both $C$ and $\Omega_{\rm pix}$ are stored in the \texttt{meta.photometry} block of each L2 file, as are the terms for \texttt{conversion\_megajanskys} and \texttt{pixel\_area}. We read both values from each individual image rather than adopting one value per filter. We note that in the process of this analysis the photometric reference files changed between \texttt{romancal} versions. From \texttt{romancal} v1.0.2 to v1.2.0, the conversion factors fell by 6--11\%, which moved the zeropoints by $+0.07$ to $+0.13$\,mag. We also found that L2 count-rate images from \texttt{romancal} v1.0.2 were 10--20\% brighter than the v1.2.0 images of the same exposures (measured with $0.4''$ apertures). We attribute this to the fact that the flat fields and gain reference files were updated from ground-calibrations to in-flight calibrations. All of the photometry in the catalogs we present here comes from the most recent \texttt{romancal} v1.2.0 calibrated images, combined with the v1.2.0 zeropoints.\\
\indent The last term in Eq. \ref{phot_calib} is $-2.5$log of the STPSF encircled-energy fraction at $r_{\rm norm}$, the radius within which the \texttt{rst1pass} library PSF is normalized to unit flux (5.5 pixels in seven filters and 12 pixels in the $F146$ filter). We take EE from the \texttt{romancal} aperture-correction reference file named in each image's metadata. These files are available via STScI Calibration Data Reference System (CRDS), where each of these filenames follows the scheme \texttt{roman\_wfi\_apcorr\_*.asdf}. Because a PSF fit with a library PSF normalized within $r_{\rm norm}$ measures the flux inside $r_{\rm norm}$, the $-2.5\log_{10}({\rm EE})$ term converts it to the total flux. We apply this calibration to every star list. Alongside each \texttt{rst1pass} list, we include a calibrated photometry column with the AB magnitude and flux density in nJy, with the calibration constants recorded in each catalog's header.

\begin{table}[!h]
\centering
\caption{Our photometric calibration of the \texttt{rst1pass} instrumental magnitudes. ZP$_{\rm AB}$ is the AB mag zeropoint from the L2 metadata described in Section \ref{sec:photcal}, $\sigma_{\textrm{zp}}$ is the robust scatter between the romancal L4 catalog and \texttt{rst1pass} AB magnitudes for our selected stars (blue data points in Figure \ref{fig:calibrated_phot_compare}), $r_{\rm norm}$ is the radius with which the PSF model is normalized to unit flux, and EE is the STPSF encircled-energy fraction within $r_{\rm norm}$.}
\label{tab:photcal}
\begin{tabular}{lcccc}
\hline
Filter & ZP$_{\rm AB}$ & $\sigma_{\textrm{zp}}$ & $r_{\rm norm}$ & EE$(r_{\rm norm})$ \\
       & (mag)         & (mag)    & (pix)          &                    \\
\hline
$F062$ & 25.938 & 0.010 &  5.500 & 0.911 \\
$F087$ & 25.627 & 0.021 &  5.500 & 0.894 \\
$F106$ & 25.713 & 0.015 &  5.500 & 0.880 \\
$F129$ & 25.741 & 0.016 &  5.500 & 0.869 \\
$F146$ & 26.949 & 0.044 &  12.000 & 0.930 \\
$F158$ & 25.749 & 0.026 &  5.500 & 0.851 \\
$F184$ & 25.277 & 0.021 &  5.500 & 0.825 \\
$F213$ & 25.225 & 0.023 &  5.500 & 0.816 \\
\hline
\end{tabular}
\end{table}

\begin{figure}[!h]
  \hspace*{-0.08\textwidth}
  \includegraphics[width=1.1\textwidth]{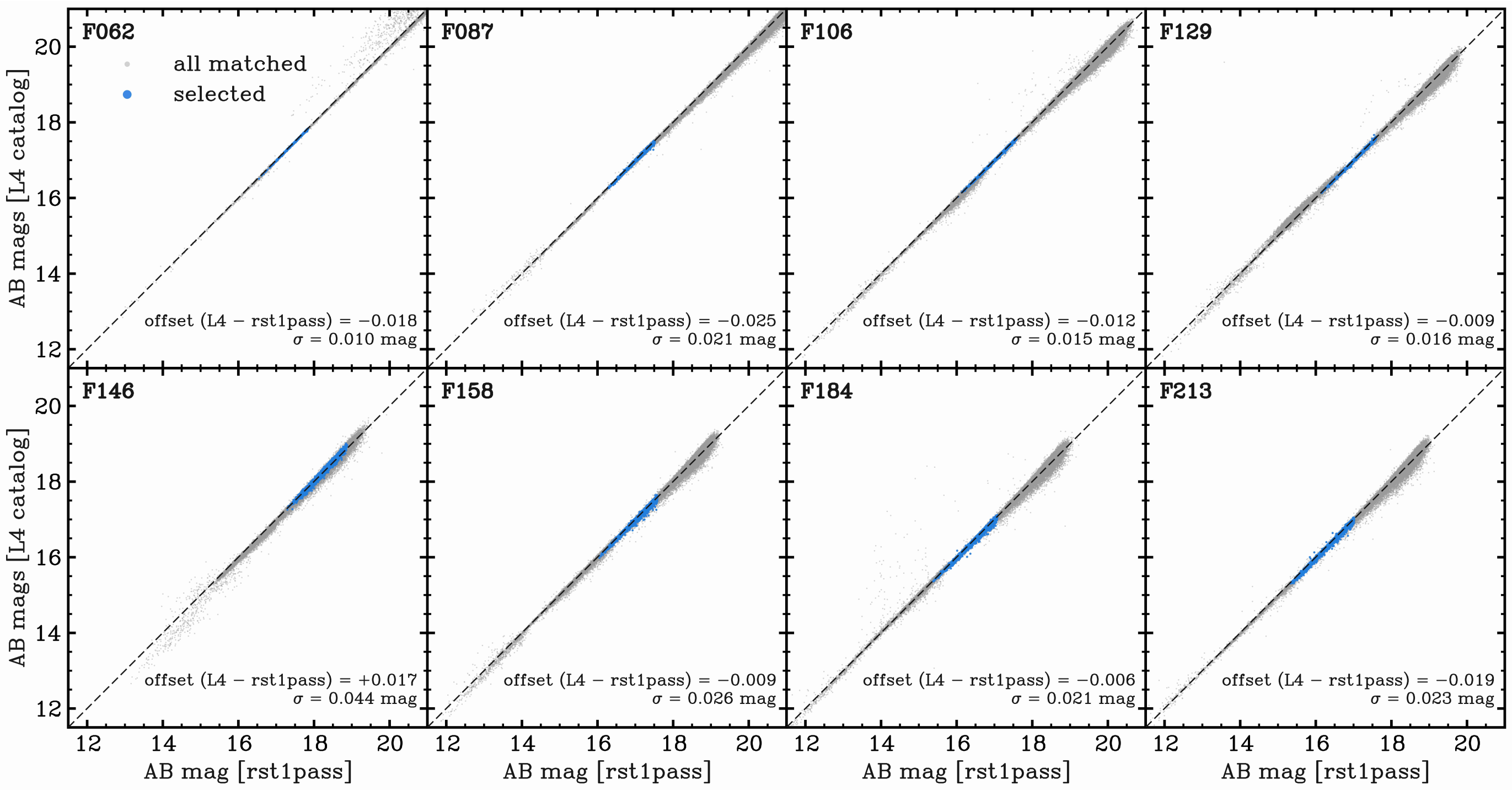}
  \caption{\footnotesize A comparison of derived AB mags from \texttt{rst1pass} photometry and the level-4 (L4) SOC catalog. Note we perform our own aperture correction to the L4 catalog's \texttt{psf\_flux} values; they are divided by the STPSF encircled energy fractions at 12 pixels before converting to AB mags. We determine that, in these crowded bulge fields, the \texttt{romancal} PSF model leaves light out of its 12 pixel normalization. This correction amounts to an average offset of 0.06 mag in the AB mags reported by the L4 catalogs.}
  \label{fig:calibrated_phot_compare}
\end{figure}

\indent Figure \textcolor{blue}{\ref{fig:calibrated_phot_compare}} shows the comparison of our calibrated AB magnitudes we derive via equation \ref{phot_calib} versus the AB magnitudes reported from the SOC's level-4 (L4) catalog products. Gray points in each panel of Figure \textcolor{blue}{\ref{fig:calibrated_phot_compare}} show all sources in common between our reduced catalog and the L4 catalog, and blue points show the subset of common stars that we select to compute the median offset and scatter ($\sigma$) between the L4 catalog magnitudes and our derived magnitudes. In order to be selected for the Figure \ref{fig:calibrated_phot_compare} comparison, a star must meet all of the following criteria: 
\begin{itemize}
    \item match between the two catalogs is within 0.3 pixels
    \item L4 catalog reports no PSF-fit flags (\texttt{psf\_flags}$\,=0$)
    \item free of \texttt{DO\_NOT\_USE} or \texttt{SATURATED} data-quality flags
    \item no extended-source flag
    \item \texttt{rst1pass} fit has $q<0.1$
    \item lies more than 20 pixels from a detector edge
    \item no \texttt{rst1pass} neighbor within 6 pixels brighter than 10\% of its own flux
\end{itemize}

\noindent We compute the offset as the median of the AB magnitude differences and $\sigma$ as $1.483$ times their median absolute deviation. For each filter, we compare one WFI01 exposure.\\
\indent There is one correction that we must apply to the L4 catalog. The \texttt{romancal} PSF reference models are normalized to unit flux within a radius of 12 pixels, so the L4 \texttt{psf\_flux}, labeled as total PSF flux, is in fact the flux within 12 pixels. Without an aperture correction, the L4 magnitudes are systematically fainter by 0.04\,mag in $F062$, up to 0.13\,mag in $F213$. This trend generally follows the growth of the PSF with wavelength. Before the comparison, we divide the L4 \texttt{psf\_flux} by the STPSF encircled energy at 12 pixels. The offsets predicted by this correction match the offsets we observed after applying it to a mean of $-0.010$\,mag, with $0.012$\,mag rms.\\

\subsection{Color Dependence of $F146$}\label{subsec:f146-color}
After the correction we just described above, the median offsets (L4 $-$ \texttt{rst1pass}) range from $-0.025$ to $+0.017$\,mag, and the scatter ranges from 0.010 to 0.026\,mag in seven of the eight filters. The exception is $F146$, with $\sigma=0.044$\,mag. As opposed to the other seven narrower-passband filters, $F146$ has a very wide passband, and its throughput is affected by the apparent colors of sources. This chromatic effect leads to different fractions of light coming through the filter at different wavelengths. We are actively developing color-dependent $F146$ PSF models to use for measuring GBTDS sources (e.g. $F146B$, $F146G$, and $F146R$), preliminary tests show that the fraction of light in the central pixel of a ``bluer" star increases by an absolute threshold of ${\sim}2\%$ compared to a ``redder" star when both are measured through the $F146$ filter.\\
\indent In future work, we will implement a color-dependent $F146$ PSF that will be calibrated by measuring the colors of the sources in the other WFI passbands. For now, we use a single $F146$ PSF model derived in the same way as the other PSF models using empirical measurements of isolated stars in the LMC. Finally, we observe no photometric trends with magnitude or position on the detector in any of the photometric filters, including $F146$. The single-filter and merged catalogs are not fully independent, however, because they both rely on the same L2 calibration. On the same stars, the \texttt{rst1pass} PSF-fit fluxes are ${\sim}5$\% lower than \texttt{rst1pass}'s own aperture fluxes within $r_{\rm norm}$, and the L4 PSF fluxes differ from the L4 catalog's own EE-corrected aperture fluxes by 0.01--0.13\,mag, depending on the aperture radius. We attribute both of these discrepancies primarily to crowding, which contaminates apertures larger than ${\sim}0.4''$ in these fields. Although we do not report photometric errors in the catalogs, we've estimated that our current absolute calibration to AB magnitudes is no better than ${\sim}0.04$\,mag. This should be considered a lower limit on the photometric uncertainty across all catalogs we present with commissioning data. We remind the reader that much of these CAR 910 data were taken early in the commissioning phase, when the telescope had not yet reached science-ready focus, alignment, and pointing stability. We expect a marked improvement in absolute photometric precision during nominal science operations.

\subsection{The Effect of Ice on Roman WFI Photometry} \label{subsec:ice}
The science operating temperature for the WFI has a setpoint of 89.5\,$K$, and the detector is passively cooled by material that redirects heat from inside the instrument to external radiator panels. Due to outgassing from materials like insulation blankets and adhesives, water vapor can enter the instrument enclosure and be deposited as water ice on the WFI detector surface (specifically on the top layer of the anti-reflective coating). Both the Gaia and Euclid missions encountered very similar outgassing and ice deposition behavior early in their missions.\\
\indent Throughout the Roman commissioning phase, the deposition rate and thickness of ice on the WFI detectors have been closely monitored by several independent commissioning groups (GSFC, OSU, RGES PIT). Ice deposition rates were also studied prior to launch, during ground thermal vacuum (TVAC) tests. A pre-flight mitigation protocol was subsequently developed. Once the ice deposition on the anti-reflective coating reaches a threshold of ${\sim}300$ nm in thickness, a decontamination procedure occurs. This involves heating the FPA and other surfaces in order to liberate the water ice where it will then escape out to space through gaps in the enclosure.\\
\indent As ice deposits on the FPA over time, this will cause light traveling through these layers to interfere. This ultimately leads the detector response function to depend on both ice thickness and wavelength, and this chromatic effect is currently being modeled during commissioning observations. This detector response model, which includes the chromatic terms, has not yet been implemented in any official SOC data processing, but we expect the initial form of this correction to be included in the Roman CRDS by the start of science operations in January 2027.\\
\indent The CAR 910.2 observations ($F087$, $F146$, $F213$) were obtained on September 29, 2026. This was approximately 4 days after a decontamination event, and the ice accumulation had reached a thickness of ${\sim}50$ nm around the time of the observations. When CAR 910.3 and CAR 910.4 were executed around October 7, the ice thickness had reached ${\sim}125$ nm. And finally, when CAR 910.5 was executed on October 19, the ice had reached a thickness of ${\sim}225$ nm. The CAR 910.5 observations took place approximately one day before a scheduled decontamination event. This means there were no decontamination events during the time between the CAR 910.2 and 910.5 observations. Full, detailed analyses of the ice model and its application to photometry are outside the scope of this work. Nonetheless, a preliminary assessment of CAR 910.2 photometry using an ice model developed by RGES PIT (private comm.) gives a correction of ($\Delta F087, \Delta F146, \Delta F213$) = [$+4.5,-1.5,-7.9$] mmag. These corrections will likely prove important for high-precision photometry like searching for transiting planet signals in the GBTDS time-series photometry \citep{wilson:2023a}, but they are significantly smaller than the adopted photometric uncertainty we use in this work (Section \ref{subsec:f146-color}).

\subsection{Depth and Luminosity Function} \label{sec:LF}
Table \ref{tab:depth} summarizes the dynamic range (saturation and depth) of the single-exposure catalogs as a function of passband. The bright limit is set by saturation, where we list the magnitude at which half of the stars are saturated. In order for us to estimate completeness limits, we would require performing artificial-star tests. This is beyond the scope of our analysis in the current work. We list the magnitude at which the luminosity function turns over and the fainter magnitude at which it has fallen to half of its peak value. In Fields 1--5, the near-infrared luminosity functions turn over at AB\,$\sim19.8$--$20.3$. In the GC field, where extinction significantly lowers the density of detectable stars, the same near-IR filters turn over about 1\,magnitude fainter, and the $F146$ luminosity function falls to half of its peak at AB\,$\sim23.3$. As mentioned previously, the depth in Fields 1--5 is set mainly by crowding rather than by extinction (i.e. photon noise).

{\color{blue}
\begin{table}[!h]
\centering
\caption{Luminosity functions showing saturation and depth of the single-exposure catalogs. $m_{\rm sat}$ is the AB magnitude at which saturation sets in. $m_{\rm peak}$ is the magnitude at which the luminosity function peaks, and $m_{1/2}$ is the magnitude at which the LF has fallen to half of its peak.}
\label{tab:depth}
\begin{tabular}{lccccc}
\hline
 & & \multicolumn{2}{c}{Fields 1--5} & \multicolumn{2}{c}{Field 6 (GC)} \\
Filter & $m_{\rm sat}$ & $m_{\rm peak}$ & $m_{1/2}$ & $m_{\rm peak}$ & $m_{1/2}$ \\
 & (AB) & (AB) & (AB) & (AB) & (AB) \\
\hline
$F062$ & 14.8 & 22.5 & 22.9 & 22.1 & 22.9 \\
$F087$ & 14.5 & 21.6 & 22.4 & 22.1 & 22.5 \\
$F106$ & 14.3 & 20.8 & 22.2 & 22.2 & 22.5 \\
$F129$ & 14.3 & 20.3 & 21.7 & 22.0 & 22.4 \\
$F146$ & 15.8 & 20.2 & 21.6 & 22.2 & 23.3 \\
$F158$ & 14.0 & 19.9 & 21.3 & 21.7 & 22.2 \\
$F184$ & 13.3 & 19.8 & 21.0 & 20.9 & 21.5 \\
$F213$ & 13.5 & 19.9 & 21.0 & 20.6 & 21.3 \\
\hline
\end{tabular}
\end{table}
}

\begin{figure}[!h]
  \centering
  \includegraphics[width=0.99\textwidth]{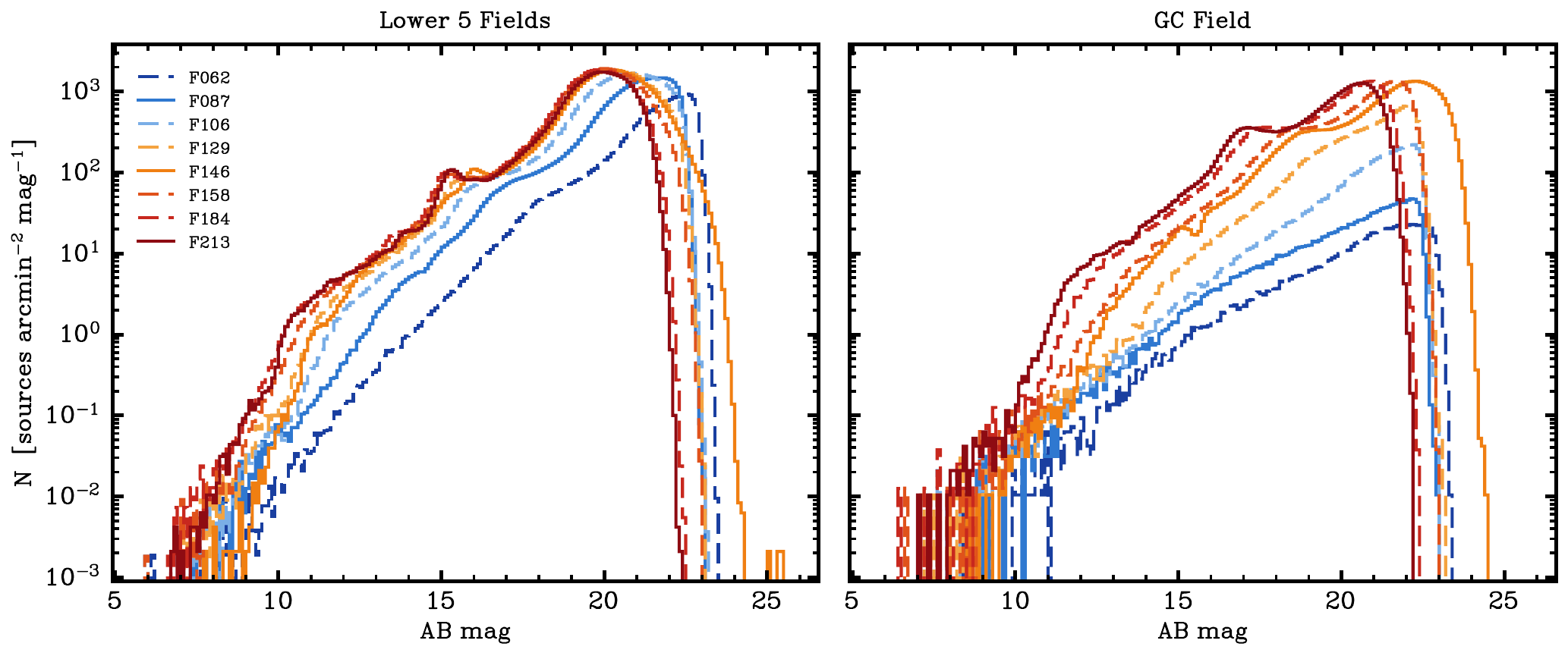}
  \caption{\footnotesize Luminosity Functions (LFs) of the eight single-filter catalogs, normalized by the sky area that each filter covers. \textit{Left:} Fields 1--5, with filters colored blue to red by wavelength (shorter to longer). \textit{Right:} the GC field (Field 6). The LF bins are 0.1\,mag in width.}
  \label{fig:LFs}
\end{figure}

Figure \ref{fig:LFs} shows the LF of each single-filter catalog in two regions: Fields 1--5 and Field 6 (GC). For each filter and region, we plot the AB magnitudes in 0.1\,mag bins and divide by the bin width and by the sky area that the given filter covers. The LF is given in stars arcmin$^{-2}$\,mag$^{-1}$. The normalization by sky area is necessary because the filters do not cover exactly the same sky area (see Section \ref{subsec:car910.5}). We exclude a very small number (0.0005\%) of saturated stars from the LF, as their fits failed to give reasonable magnitude values. \texttt{rst1pass} reported instrumental magnitudes near zero for these stars and therefore spurious AB magnitudes of 25--27. However they remain in the catalog files with the saturation flag ([\texttt{sat}] in per-filter catalogs, [\texttt{F\_sat}] in the merged catalog), users should remove them by rejecting saturated stars with instrumental magnitude $>-1$.\\
\indent In Fields 1--5, all eight LFs rise steeply from the bright end. The near-infrared LFs ($F129$--$F213$) show a clear bump around AB ${\sim}$ 15.0, which we identify as the bulge red clump population. At AB\,$>$ 16, the near-infrared LFs nearly coincide and they appear to peak at $2\times10^3$ stars arcmin$^{-2}$\,mag$^{-1}$ near AB = 20. As expected, the optical LFs ($F062$, $F087$, blue lines in Figure \ref{fig:LFs}) have lower surface density than the near-infrared LFs at magnitudes brighter than AB\,$\sim20$. However their counts peak at fainter magnitudes due to the red colors of reddened bulge stars. Their red clump is weaker and broadened, as expected from differential extinction and reddening. We emphasize the steep decline of each LF reflects incompleteness in the crowded single-exposure images, and not the expected depth of the full GBTDS survey. A search through deeply stacked images of the GBTDS fields will find significantly more stars, like the future Microlensing Science Operations System (MSOS) pipeline will do. \\
\indent The right panel of Figure \ref{fig:LFs} shows the star counts in Field 6 (GC), where extinction spreads the LFs much further apart. Over most of the magnitude range, the $F062$ and $F087$ LFs lie ${\sim}2$\,dex below the highest surface density LF, $F213$. The red clump appears as a plateau near AB\,$\sim17$ in the redder passbands, ${\sim}2$\,mag fainter than the lower Fields 1--5. This is clearly due to the much higher extinction toward this sightline. Finally, because the density of detectable stars is lower, the GC field LFs extend fainter than those of Fields 1--5 (i.e. crowding limit vs. photon limit).

\section{Discussion and Conclusions} \label{sec:conclusion}

We have presented a preliminary catalog of point sources in the Roman GBTDS fields, measured with \texttt{rst1pass} in single L2 exposures from Commissioning Activity Request 910.2--910.5. The catalog contains approximately 57.5 million quality sources measured in up to eight WFI filters. We report empirical surface densities which vary significantly as a function of sky location and passband. Our derived AB magnitudes agree with the aperture-corrected SOC L4 catalogs to within 0.025\,mag in the median and with 0.044\,mag of scatter at most. Our \texttt{rst1pass} astrometry is pushed into the Gaia DR3 reference frame through the WCS and the positions are reliable at the ${\sim}15$\,mas level. The empirically derived PSF models differ from detector to detector by up to $10\%$ of the PSF peak, and the differences are largest in the bluest filters.

Users of this catalog should keep the following limitations in mind:
\begin{itemize}
    \item \textit{Observatory Performance.} CAR 910 was conducted early in Roman commissioning when some critical components, like pointing stability, telescope focus, and high-precision guiding, were not yet in science-ready modes.
    \item \textit{Single exposures.} Nearly every measurement comes from a single 67s exposure. The catalogs here are significantly shallower than the catalogs that MSOS will build from deep stacked images.
    \item \textit{Completeness.} In the lower Fields 1--5, crowding sets the faint limit (Table \ref{tab:depth}). We have not run artificial-star tests, so neither the catalog nor LFs are completeness corrected.
    \item \textit{Saturated stars.} Saturated star photometry has not yet been perfected in real Roman data, and their magnitudes and positions are less reliable than unsaturated stars.
    \item \textit{Absolute calibration.} Our calibrated magnitudes are tied to \texttt{romancal} v1.2.0, and later reprocessing of this commissioning data may shift them.
    \item \textit{PSF library.} A single, very-wide $F146$ PSF model was used to measure photometry and astrometry, whereas a better representation of the $F146$ PSF would be a color-dependent model.
    \item \textit{Spurious sources.} Our cut on $q$ removes most non-stellar sources and artifacts, but likely not all of them.
\end{itemize}

Table \ref{tab:catalog_quicklook} shows a randomly selected subset of measured sources in the merged GBTDS commissioning catalog. We show only an abbreviated version with select columns for \texttt{ra}, \texttt{dec}, \texttt{nfilt}, \texttt{field}, \texttt{WFI\_det}, and the eight-filter photometry. \texttt{nfilt} is the number of filters that a given source was measured in (1--8), \texttt{field} is the GBTDS field that the source was detected in (1--6), and \texttt{WFI\_det} gives the WFI detector that the source was measured in (1--18). The full merged catalog has 65 total columns. \\
\indent Finally, we intend for this catalog to be used as an early resource for preparing Roman Cycle 2 proposals and Season 1 of the GBTDS. While we encourage scientific studies using this catalog, the expectation is that this product will be superseded by a much higher-quality catalog produced by MSOS during GBTDS Season 1.

\section*{Data Availability}
The Roman GBTDS commissioning catalog is publicly available on the Roman Research Nexus (RRN). For instructions on how to access the data, we recommend following the guide at \url{http://rges-pit.org/gbtds-commissioning-catalog}. The catalog is also available on Zenodo at \url{https://doi.org/10.5281/zenodo.24993197}

\begin{sidewaystable}
\centering
\caption{Subset of the GBTDS Commissioning Catalog. 26 randomly chosen sources with $17<F146<20$, drawn from all six fields and all 18 WFI detectors. Of these sources, 21 were measured in all eight filters and five sources were measured in fewer than eight filters.}
\label{tab:catalog_quicklook}
\footnotesize
\setlength{\tabcolsep}{4pt}
\begin{tabular}{lccccccccccccc}
\hline
\texttt{id} & \texttt{ra} & \texttt{dec} & \texttt{nfilt} & \texttt{field} & \texttt{WFI\_det} & $F062$ & $F087$ & $F106$ & $F129$ & $F146$ & $F158$ & $F184$ & $F213$ \\
 & (deg) & (deg) & & & & (AB) & (AB) & (AB) & (AB) & (AB) & (AB) & (AB) & (AB) \\
\hline
RGES175047.998$-$300047.84 & 267.699990 & $-$30.013288 & 8 & 1 & 2 & 20.06 & 18.67 & 18.02 & 17.75 & 17.75 & 17.56 & 17.62 & 17.80 \\
RGES175125.279$-$300309.72 & 267.855327 & $-$30.052701 & 8 & 1 & 6 & 20.77 & 19.13 & 18.23 & 17.79 & 17.86 & 17.49 & 17.45 & 17.72 \\
RGES174901.513$-$295656.45 & 267.256306 & $-$29.949013 & 8 & 1 & 13 & 22.86 & 20.26 & 18.90 & 18.17 & 18.02 & 17.70 & 17.56 & 17.66 \\
RGES174855.581$-$294653.81 & 267.231588 & $-$29.781614 & 4 & 1 & 18 & --- & --- & --- & 19.90 & 19.75 & 19.40 & 19.17 & --- \\
RGES175132.953$-$294528.60 & 267.887305 & $-$29.757943 & 8 & 2 & 1 & 22.80 & 20.80 & 19.88 & 19.40 & 19.42 & 19.15 & 19.02 & 19.29 \\
RGES175110.608$-$294439.71 & 267.794200 & $-$29.744365 & 5 & 2 & 1 & --- & 21.35 & $\cdots$ & 19.82 & 19.78 & $\cdots$ & 19.62 & 19.61 \\
RGES175248.934$-$294745.24 & 268.203892 & $-$29.795900 & 8 & 2 & 9 & 21.69 & 20.04 & 19.40 & 19.11 & 19.11 & 18.87 & 18.86 & 19.15 \\
RGES174945.066$-$293420.03 & 267.437774 & $-$29.572231 & 8 & 2 & 17 & 22.29 & 20.02 & 18.70 & 18.07 & 18.00 & 17.71 & 17.58 & 17.68 \\
RGES175232.173$-$291217.86 & 268.134055 & $-$29.204962 & 8 & 3 & 3 & 21.96 & 18.85 & 17.84 & 17.36 & 17.33 & 16.98 & 16.91 & 17.12 \\
RGES175256.989$-$291044.76 & 268.237455 & $-$29.179101 & 8 & 3 & 3 & 22.16 & 20.42 & 19.68 & 19.44 & 19.40 & 19.01 & 18.99 & 19.39 \\
RGES175247.519$-$293246.95 & 268.197997 & $-$29.546376 & 8 & 3 & 4 & 20.71 & 19.07 & 18.23 & 17.86 & 17.76 & 17.55 & 17.50 & 17.71 \\
RGES175258.676$-$292358.69 & 268.244485 & $-$29.399635 & 8 & 3 & 5 & 21.91 & 20.46 & 19.74 & 19.48 & 19.49 & 19.28 & 19.32 & 19.56 \\
RGES175411.675$-$291755.44 & 268.548645 & $-$29.298734 & 8 & 4 & 7 & 21.65 & 20.31 & 19.47 & 19.21 & 19.22 & 19.00 & 19.01 & 19.07 \\
RGES175419.658$-$290733.83 & 268.581909 & $-$29.126065 & 8 & 4 & 8 & 20.34 & 19.40 & 18.85 & 18.77 & 18.72 & 18.58 & 18.68 & 19.06 \\
RGES175313.092$-$285150.45 & 268.304550 & $-$28.864013 & 8 & 4 & 11 & 22.19 & 20.47 & 19.69 & 19.26 & 19.26 & 19.12 & 19.16 & 19.28 \\
RGES175206.253$-$285153.50 & 268.026055 & $-$28.864860 & 8 & 4 & 14 & 19.64 & 18.11 & 17.33 & 17.08 & 17.12 & 16.94 & 16.93 & 17.15 \\
RGES175406.445$-$283642.45 & 268.526854 & $-$28.611792 & 6 & 5 & 2 & 21.71 & 19.99 & $\cdots$ & 18.89 & 19.00 & $\cdots$ & 18.68 & 18.94 \\
RGES175450.001$-$284151.97 & 268.708337 & $-$28.697770 & 8 & 5 & 5 & 21.05 & 19.75 & 19.11 & 18.85 & 18.86 & 18.65 & 18.69 & 18.93 \\
RGES175506.589$-$284602.26 & 268.777453 & $-$28.767296 & 8 & 5 & 8 & 21.86 & 20.44 & 19.81 & 19.48 & 19.60 & 19.32 & 19.34 & 19.42 \\
RGES175209.298$-$283833.10 & 268.038741 & $-$28.642527 & 8 & 5 & 16 & 22.47 & 20.08 & 18.90 & 18.27 & 18.37 & 17.92 & 17.89 & 17.96 \\
RGES175203.379$-$283502.28 & 268.014078 & $-$28.583966 & 8 & 5 & 16 & 21.04 & 19.93 & 19.36 & 19.04 & 18.94 & 18.72 & 18.75 & 18.98 \\
RGES174548.233$-$290644.04 & 266.450970 & $-$29.112234 & 8 & 6 & 10 & 21.90 & 20.27 & 19.61 & 19.32 & 19.29 & 19.03 & 19.11 & 19.22 \\
RGES174645.882$-$285247.16 & 266.691177 & $-$28.879766 & 3 & 6 & 12 & --- & --- & $\cdots$ & $\cdots$ & 19.63 & $\cdots$ & 18.25 & 17.68 \\
RGES174513.890$-$290020.15 & 266.307877 & $-$29.005596 & 7 & 6 & 13 & --- & 21.91 & 19.68 & 18.46 & 18.07 & 17.63 & 17.30 & 17.23 \\
RGES174552.850$-$285107.53 & 266.470207 & $-$28.852092 & 8 & 6 & 15 & 22.01 & 20.43 & 19.56 & 19.09 & 19.01 & 18.69 & 18.54 & 18.73 \\
RGES174519.276$-$284956.37 & 266.330317 & $-$28.832324 & 8 & 6 & 18 & 22.06 & 20.25 & 19.39 & 19.02 & 18.98 & 18.74 & 18.66 & 18.83 \\
\hline
\end{tabular}
\end{sidewaystable}

\section*{Acknowledgments}

Funding for the Roman Galactic Exoplanet Survey Project Infrastructure Team is provided by the Nancy Grace Roman Space Telescope Project through the National Aeronautics and Space Administration grant 80NSSC24M0022. This work made use of services provided by the Roman Research Nexus, a cloud-based science platform developed, maintained and supported by the Space Telescope Science Institute, which is operated by the Association of Universities for Research in Astronomy, Inc., under NASA contract 80GSFC190054 for Roman.\\
\\
\textit{Software:} asdf (ASDF Developers), astropy (\textcolor{blue}{Astropy Collaboration} \cite*{astropy:2013, astropy:2018a, astropy:2022}), matplotlib \citep{hunter:2007a}, numpy \citep{harris:2020array}, romancal (STScI), rst1pass (J. Anderson), xym2mat (J. Anderson)

\medskip
\printbibliography

\end{document}